%% file: main.tex
\pdfoutput=1
\documentclass[conference]{IEEEtran}

\input{macros.tex}
\input{includes.tex}
\input{results/setup_generated_macros.tex}
\input{results/rq1a_reachability_macros.tex}

\input{results/rq1a_stability_macros.tex}
\input{results/rq1b_survival_macros.tex}

\input{results/rq1b_killrate_macros.tex}

\input{results/rq2_fuzz_macros.tex}

\input{results/rq1a_shared_macros.tex}

\input{results/rq1a_runtime_macros.tex}

\input{results/rq1b_survivors_macros.tex}

\input{results/rq2_unreached_fuzz_macros.tex}
\input{results/rq1a_matrix_macros.tex}

\input{results/rq1a_cache_macros.tex}

\input{results/rq1a_isocache_macros.tex}

\input{results/rq3_reduction_macros.tex}

\input{results/rq1b_const_folding_macros.tex}

\input{results/setup_cts_counts.tex}

\begin{document}
\title{Mutation Testing and Fuzzing at Scale: \\ Growing the WebGPU Conformance Test Suite}

\author{\IEEEauthorblockN{Amber Gorzynski}
\IEEEauthorblockA{Imperial College London\\
London, UK \\
amber.gorzynski22@imperial.ac.uk}
\and
\IEEEauthorblockN{Alastair F. Donaldson}
\IEEEauthorblockA{Imperial College London \\
London, UK \\
alastair.donaldson@imperial.ac.uk
}}

\maketitle

\begin{abstract}
  We investigate the potential for the combination of fuzzing and mutation testing to help find and fill gaps in production end-to-end (E2E) test suites.
  Such suites exercise a system through its external interface, so that a single suite can test any implementation of an open standard.
  A thorough suite should nonetheless exercise the rich behaviours that occur several layers below that interface, and maintainers need an automated means of discovering where it fails to do so.
  We study this via a large case study on WebGPU, a JavaScript API for in-browser GPU computing, with the aim of strengthening the \emph{shader} tests of the WebGPU Conformance Test Suite (CTS), which every WebGPU implementation is expected to pass.
  We inject synthetic faults into the shader compiler of the open-source Mesa graphics stack, several layers below the WebGPU API and shared by Mesa's software renderer and its drivers for a range of GPUs.
  Running every shader test against every mutant would take hundreds of machine years. We instead record which tests reach each mutant and check survival only for mutants reached by few tests, which efficiently identifies potential weaknesses: mutants reached by no test, or surviving every test that reaches them.
  We then run WGSLsmith, a fuzzer whose generated shaders have behaviour fixed by the WebGPU Shading Language standard, with and without each such mutant.
  A generated shader that kills a mutant is reduced to a small test whose oracle is determined by the standard rather than by any particular implementation, making it fit for inclusion in the CTS.
  Prior work has combined randomised test generation and mutation testing to produce unit tests that characterise the current behaviour of a codebase, but the E2E setting raises distinct challenges: tests share resources that obscure which test reaches each mutant, and the mutants lie several layers below the interface at which tests are written. To our knowledge ours is the first work to use this combination to generate robust E2E conformance tests, and the first to apply mutation testing to a GPU conformance suite.
  While our case study leverages various WebGPU-specific components, our overall approach to strengthening E2E test suites is not WebGPU-specific and could be applied more generally. We discuss our experience contributing a first batch of tests to the CTS.
\end{abstract}

\section{Introduction}\label{sec:introduction}

End-to-end (E2E) test suites aim to detect faults anywhere within a software system by exercising
the system under test (SUT) as a whole, through its external interface, and checking its observable behaviour.
Unlike unit tests, E2E tests can expose faults in the interactions between different components. For example, E2E testing of a compiler will exercise multiple compiler passes run in sequence, which may expose bugs that would be hidden were each pass only tested in isolation. In addition, because E2E tests are not tied to a particular implementation, one E2E test suite can be used to test many distinct implementations of an open standard. For example, C/C++ compilers can be tested using a single suite of programs, such as SuperTest~\cite{supertest}, JavaScript engines~\cite{v8,spidermonkey} can be tested against the ECMAScript conformance suite Test262~\cite{test262}, and WebGPU implementations~\cite{dawn,wgpu} can be tested against the WebGPU Conformance Test Suite~\cite{webgpucts}.

Designing E2E tests is challenging. Potential faults and the test oracle may be separated by many layers of the software stack, which can make it difficult for a given test to detect the effect of a downstream fault. Tests must be written in the input language of the top layer, which can make it hard to ensure that the downstream layers are thoroughly tested. A systematic approach is therefore needed to identify and address potential weaknesses of an E2E test suite with respect to downstream components.

In this paper we explore how to improve E2E test suites using a combination of mutation testing and fuzzing. Mutation testing~\cite{Ammann_Offutt_2008,
  mutation_survey} injects synthetic faults, yielding \emph{mutants}, to identify potential weak points in the test suite:
a mutant that causes no test to fail (is not \emph{killed})
constitutes a potential weakness.
A fuzzer then generates tests and runs each with and without a surviving mutant; a difference in output exposes the mutant.
A generated test that kills a previously surviving mutant is automatically reduced to a small test whose expected output is the output observed without the mutant.
In this form it is suitable for inclusion in the test suite, closing the gap in the suite that the mutant revealed.

Mutation testing has been combined with randomised test generation for unit testing~\cite{fraser_zeller, evosuite, evosuite_at_scale}, to synthesise suites with high mutation scores. However, the oracle of the resulting tests is the SUT's own behaviour at generation time---a \emph{regression} or \emph{consistency} oracle~\cite{DBLP:conf/ecoop/Xie06,bolton2005testingwithoutamap}---so a later failure shows only that behaviour has changed, which may be a bug or an intended implementation change. Such \emph{characterization tests}~\cite{feathers2004working} are a useful safety net for legacy code, but every failure must be triaged, so they cannot serve as trustworthy regression tests on their own.

In the E2E setting this problem disappears when the SUT implements an open standard: the standard, rather than any particular implementation, defines the expected behaviour.
A test whose oracle is derived from the standard---so that it fails only when a requirement of the standard is violated---can therefore serve as a trustworthy regression and conformance test for \emph{any} SUT that claims to implement the standard.
Moreover, in the domain of compilers, random program generators (compiler fuzzers) that produce exactly this kind of test already exist.
Csmith~\cite{csmith} generates well-defined C programs, and WGSLsmith~\cite{wgslsmith} does the same for the WebGPU Shading Language (WGSL); in both cases the behaviour of each generated program is fully determined by the language standard, so a program together with its expected output constitutes a conformance test.
There is thus a real, and to the best of our knowledge unexplored, opportunity: to combine mutation testing with such generators to produce highly rigorous E2E tests, and to do so against a production conformance suite rather than in isolation.

Combining such generators with mutation testing to strengthen a production E2E suite nonetheless raises difficulties that do not arise at the unit level. First, production E2E frameworks are optimised for throughput, so tests share expensive resources; for example, many WebGPU CTS tests run in one process and reuse a single GPU device~\cite{webgpucts_gpudevices}. This makes it harder to attribute the reaching or killing of a downstream mutant to an individual test. Second, unit-level generators such as EvoSuite~\cite{evosuite} invoke the mutated code directly, so they can measure how close a candidate test comes to reaching and infecting a mutant and edit it to get closer. In the E2E setting, tests are written at the top of the stack and the mutants lie several layers below, so this feedback is unavailable and steering generation towards particular mutants is difficult.

We present what is, to the best of our knowledge, the first large-scale investigation of using mutation testing and fuzzing to identify and address weaknesses in a production E2E test suite. We approach this through a case study on WebGPU, a Web API for GPU graphics and compute. We focus on the shader subtree of the WebGPU Conformance Test Suite (CTS), which comprises \CtsShaderTests{} tests that every WebGPU implementation is expected to pass.

The tests run WGSL shaders, which Dawn~\cite{dawn}, Chromium's WebGPU implementation, compiles to SPIR-V and passes to Lavapipe~\cite{lavapipe}, a Vulkan driver in Mesa~\cite{mesa}, the standard open-source Linux graphics stack. We mutate Mesa's NIR compiler using Dredd~\cite{SPLASH-ISSTA-Dredd}; because NIR is shared across Mesa's drivers, including those for AMD and Intel GPUs, gaps in how the CTS exercises it matter beyond Lavapipe. We generate tests with WGSLsmith~\cite{wgslsmith}, whose shaders match the form of existing CTS tests.

Naively applying mutation testing at this scale is infeasible: running the CTS shader subtree with 4-way parallelisation against every mutant would take \MutantMatrixTimeYEARS{} years (\MutantMatrixTimeCPUYEARS{} CPU years). We therefore measure which tests \emph{reach} (execute) each mutant, and prioritise those reached by the fewest tests, which are the cheapest to check for survival and may lie in undertested code. Mutants that no test reaches, or that survive every test that reaches them, are potential weaknesses in the CTS; some may be equivalent, but since we aim to add tests rather than compute a mutation score, these cost time without biasing our results (\Cref{sec:approach.equivalent}). We then run WGSLsmith-generated shaders with and without each such mutant, and reduce each mutant-killing program into a test suitable for inclusion in the CTS.

Our research questions are:

\begin{itemize}
    \item \textbf{RQ1 (Identifying and prioritising testing gaps):} \RQOne{}
    \item \textbf{RQ2 (Generating programs to address testing gaps):} \RQTwo{}
    \item \textbf{RQ3 (Synthesising and integrating generated tests):} \RQThree{}
\end{itemize}

In summary, our major contributions are:
\begin{itemize}
    \item A conceptual framework for applying mutation testing and fuzzing to production-scale E2E test suites: identifying weaknesses through per-test reachability and prioritised survival checking, generating programs at the top layer of the stack to address them, and transforming these programs into new suite tests (\Cref{sec:approach}).
    \item A large-scale case study applying this framework to the WebGPU CTS and Mesa's NIR compiler, which demonstrates the feasibility of the approach and exposes the challenges that arise at production scale (\crefrange{sec:eval-rq1}{sec:eval-rq3}).
    \item Evidence that the CTS has substantial gaps in its coverage of the compiler: of \MutantsTotal{} mutants, \FuzzUnrSurvivors{} are never reached by the CTS and \FuzzSurvivors{} are reached but not killed, and fuzzing kills \FuzzUnrUnion{} and \FuzzUnion{} of these respectively.
\end{itemize}

Our framework and case study have led to concrete improvements to the WebGPU CTS. A key measure of any approach to suite improvement is whether its output is useful to the people who maintain the suite. We put this final stage into practice by working with the Google engineers who maintain the CTS: five of our mutant-killing tests have been reviewed and merged into the suite~\cite{cts_mutation_pr}. Although our case study is focused on WebGPU, the approach is not tied to any particular domain, and we see it as a foundation for automated E2E test generation.

\paragraph*{Data and code availability}
All code, raw experiment output and analysis scripts are archived on Zenodo~\cite{zenodo_data}, together with the Docker images in which the experiments ran~\cite{zenodo_images}; every number, table and figure in this paper can be regenerated from the archive. The code is also available at \url{https://github.com/mc-imperial/dredd-webgpu-testing}.

\paragraph*{Statement on AI usage}
Claude Opus 5.5 (Anthropic) was used to assist in the creation of scripts for running the experiments and processing their results. All scripts, and the results they produced, were carefully checked by the authors.

\section{Background}\label{sec:background}

\subsection{Mutation testing}\label{sec:background.mutation}

Mutation testing~\cite{Ammann_Offutt_2008, mutation_survey,budd,1646911} can be used to evaluate and improve test-suite effectiveness. It involves injecting small synthetic faults (mutants) into a SUT and running the test suite on each mutant. Any test that passes without the mutant and fails with it is said to \emph{kill} the mutant. Mutants that are not killed by any test are said to \emph{survive} the test suite. Surviving mutants indicate potential weaknesses in the test suite and can guide the generation of new tests~\cite{mutation_survey,mutation_appropriate}.

Empirical studies suggest that a test suite that is effective at detecting injected faults is also effective at detecting real bugs~\cite{mutation_appropriate}. Under this assumption, tests generated to kill surviving mutants also help to detect future bugs.

The RIPR model~\cite{ripr_model} describes the conditions under which a test detects a fault. The test must \emph{reach} the faulty code; the fault must \emph{infect} the program state; the infection must \emph{propagate} to the program's output; and the test oracle must check the part of the output that is affected, such that the fault is \emph{revealed}. Mutation testing inherits these conditions: a test kills a mutant only if all four hold.

\paragraph*{Equivalent mutants}
An \emph{equivalent} mutant is semantically equivalent to the original code, so no test can kill it. Two mutants are \emph{redundant} with respect to each other if they are equivalent to one another, so that any test killing one kills the other.

\paragraph*{The Dredd mutation testing tool}\label{sec:background.dredd}

Dredd~\cite{SPLASH-ISSTA-Dredd} is a tool that injects mutants into C/C++ code. We use it to perform the first step of mutation testing: mutating the Mesa compiler. Dredd modifies the code such that it remains syntactically valid, while its semantics can be altered by enabling a mutant at run time. It supports mutation operators including statement deletion, binary operator replacement, unary operator insertion, and replacement of expressions with constants.

Dredd follows the \emph{mutant schemata} approach~\cite{mutant_schemata}, in which all potential mutants are injected simultaneously. Each mutant is instrumented with an ID and a toggle that allows the user to \textit{enable} or \textit{disable} the mutant via an environment variable. All mutants are disabled by default, so the mutated code behaves exactly like the original unless a mutant is enabled. This approach avoids recompiling and re-linking the SUT for each mutant, which would be infeasibly slow. Dredd also applies known optimisations to reduce the number of injected mutants~\cite{DBLP:journals/stvr/JustS15}.

Dredd also provides a \emph{tracking} mode. This records which mutant IDs are reached during a run without actually enabling any mutants. An environment variable specifies a file to which reached mutant IDs are written. Each mutant ID is written to the \emph{reachability file} only on first execution for efficiency.

\subsection{WebGPU}\label{sec:background.webgpu}

WebGPU~\cite{webgpu_spec} is a JavaScript API that enables web applications to access local GPU hardware. It succeeds WebGL~\cite{webgl} by offering improved compute support,
which benefits applications such as complex animations and
machine-learning workloads.
WebGPU aims to prevent GPU attacks such as LeftoverLocals, which recovered another process's LLM responses from uncleared local memory~\cite{sorensen2024leftoverlocalslisteningllmresponses}, so robust conformance testing of implementations is essential.

\begin{figure}[htbp]
\centering
\includegraphics[width=\linewidth]{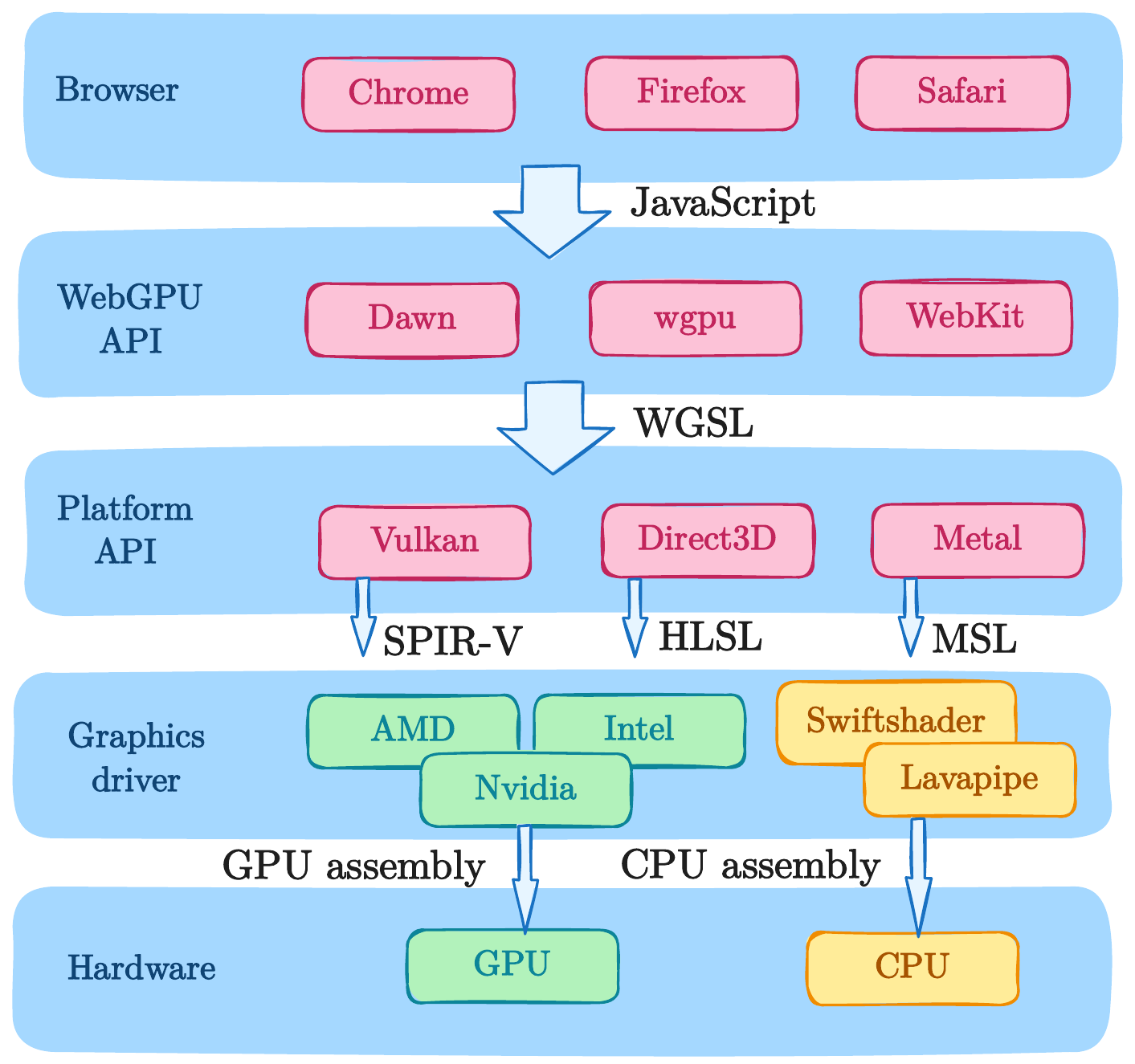}
\caption{WebGPU graphics stack}
\label{fig:graphics_stack}
\end{figure}

\Cref{fig:graphics_stack} summarises the WebGPU stack. Several
implementations exist, including Dawn~\cite{dawn}, wgpu~\cite{wgpu},
and WebKit's implementation~\cite{webkit}. JavaScript API calls contain shaders
written in WGSL, which are compiled to
platform-specific shading languages or intermediate representations
(e.g.\ SPIR-V, HLSL, MSL) before being passed
to third-party GPU compilers for compilation to GPU-specific assembly for execution.

The initial WGSL compilation stage performs relatively limited
optimisation: downstream compilers are already highly optimising, and, by design, compiled WGSL shaders are not hardware-specific, which limits the scope of meaningful optimisation. We therefore focus our
case study on downstream compilation
(\Cref{sec:background.mesa}).

\subsection{The WebGPU Conformance Test Suite (CTS)}\label{sec:background.cts}

The WebGPU Conformance Test Suite (CTS)~\cite{webgpucts} is designed to thoroughly test the behaviour of WebGPU implementations with respect to the WebGPU specification~\cite{webgpu_spec}. At the time of writing, it consists of \CtsTestsTotal{} individual tests. Each test includes a concrete oracle, for example assertions over shader output buffers. The CTS is independent of any particular implementation: it checks expected API behaviour rather than internal details. Implementations such as Dawn should pass the CTS to be conformant with the specification.

The CTS is organised as a tree, and subtrees group related tests by area. Leaves are individual test cases that are instantiated with a particular set of parameters.

\subsection{Mesa and Lavapipe}\label{sec:background.mesa}

Mesa~\cite{mesa} is an open-source implementation of several graphics APIs. Its drivers share a common intermediate representation, NIR, together with a large set of generic NIR optimisations, so a fault in NIR can affect every Mesa driver, including those for AMD and Intel GPUs. Lavapipe~\cite{lavapipe} is Mesa's software Vulkan driver: it translates SPIR-V into NIR, applies these optimisations, and then compiles the result to run on the CPU (via LLVM). It is widely used for testing when hardware GPUs are unavailable or unreliable.

\subsection{WGSLsmith}\label{sec:background.wgslsmith}

Fuzzing generates large numbers of test inputs automatically~\cite{fuzzing_seminal,fuzzingbook2024}. We use a fuzzer to generate large numbers of tests that may be able to kill mutants that survive the CTS.

WGSLsmith~\cite{wgslsmith} is a random program generator for WGSL. It generates deterministic compute shaders that write their results to an output buffer, and avoids undefined behaviour through a \emph{reconditioning} pass that wraps potentially unsafe operations.

\section{Approach}\label{sec:approach}

Our approach has three parts: we identify and prioritise potential weaknesses using mutation analysis (\Cref{sec:approach.weaknesses,sec:approach.cts_survival}), generate programs that can expose those weaknesses (\Cref{sec:approach.fuzz}), and finally transform these programs into tests that can be added to the test suite (\Cref{sec:approach.reduce}).

\subsection{Identifying and prioritising test-suite weaknesses}\label{sec:approach.weaknesses}

Our goal is to produce new tests rather than measure a mutation score. It is therefore not necessary to find \emph{every} surviving mutant, but we must be confident that those we identify \emph{do} survive, to avoid adding redundant tests.

We mutate Mesa's NIR shader compiler because it is shared across Mesa's drivers (\Cref{sec:background.mesa}); improved CTS thoroughness will therefore have impacts beyond Lavapipe. Additionally, the WebGPU team advised us that Lavapipe is the most stable driver for the CTS~\cite{DevelopersPersonalCommunication}.

Checking every mutant would be infeasible (\Cref{sec:introduction}). We therefore use reachability (\Cref{sec:background.mutation}) to prioritise: mutants reached by \emph{no} test cannot be killed and so need no further checks; mutants reached by the fewest tests are the cheapest to check. Both require accurately knowing which tests reach which mutant.

\paragraph*{Equivalent and redundant mutants}\label{sec:approach.equivalent}
Both kinds of weakness may include equivalent mutants (\Cref{sec:background.mutation}). In mutation analysis these are problematic because they bias the mutation score. However, equivalent mutants cannot bias our results: at worst they will waste the time spent analysing them. By definition, an equivalent mutant survives every test that reaches it and cannot be killed by any generated program (\Cref{sec:approach.fuzz}). This means it will never give rise to a new test. During survival checking, an equivalent mutant always incurs the maximum cost, because every test that reaches it must be run. Prioritising least-reached mutants bounds this cost to the few tests that reach each one, and unreached equivalent mutants cost nothing at this stage. Similarly, redundant mutants may lead to several programs that address the same weakness, but these typically converge to a single test during reduction (\Cref{sec:eval-rq3}).

\paragraph*{Measuring reachability: execution models}

Whether a test reaches a mutant can legitimately depend on how the test is executed. Under \shared{} execution, tests run together in one process. Under \isolated{} execution, each test runs in its own process.

The CTS supports \shared{} execution by running a subtree in one process and reusing expensive WebGPU devices\footnote{A device represents a logical connection to the underlying WebGPU implementation~\cite{WebGPUSpecDevices}, and every non-trivial WebGPU program requires one.} across tests. However, code that sets up a shared resource is executed only by the first test to use it. Device initialisation involves the Mesa compiler, so \shared{} execution attributes mutants in that code to a single test, even though every test would reach them in isolation. Such mutants appear cheap to check under \shared{} execution, whereas confirming their survival would require running every test.

\paragraph*{Attributing reachability to tests}

In addition to the fundamental difference in reachability between execution models, \shared{} execution introduces challenges around test attribution. Under \isolated{} execution attribution is trivial, because each process runs exactly one test. But within a shared process, the mutated component may have no notion of tests, which exist several layers up the stack. Test boundaries must therefore be signalled to the part of the code that is recording reachability so that the mutant is correctly attributed.

We instrument the CTS, Dawn and the interface between them to point Dredd's reachability file to a test-specific file. Because Dredd records each mutant only on first execution within a process (\Cref{sec:background.dredd}), we also add a reset point to Mesa that clears its tracking flags at the start of pipeline creation, which precedes shader compilation.\footnote{So that tests creating many pipelines are not slowed by repeated resets, the reset runs only when the reachability file has changed, i.e.\ once per test.}

\paragraph*{Persistent state across processes}

Separately from the execution model, state that persists across processes, such as caches, can also affect reachability, even if each test is executed in isolation. For example, the Mesa shader cache stores shaders on disk, which means that they persist across processes. In the event of a cache hit, Mesa skips part of the compilation process: the reachability of mutants in this part of the compiler depends on the cache contents.

\paragraph*{Reference execution model for reachability measurement}

We use \isolated{} execution with the shader cache disabled as our reference execution model: it is the only configuration in which no state carries over between tests.

\subsection{Executing the CTS to identify surviving mutants}\label{sec:approach.cts_survival}

Unreached mutants do not require a survival check, but they are not necessarily weaknesses. In our case, NIR supports a wider range of types than WGSL; some NIR code is unlikely to be applicable for WebGPU. We therefore also want to identify mutants that the test suite reaches but does not kill. In RIPR terms, unreached mutants fail reachability, whereas mutants that are reached but not killed fail at infection, propagation or revealing (\Cref{sec:background.mutation}).

Starting with the least-reached mutants, we run each reaching test in isolation with and without the mutant; a mutant is killed if a passing test fails, crashes or times out, and we stop at the first kill.

The output of this stage is two kinds of potential weakness: \emph{unreached} and \emph{surviving} mutants.

\subsection{Generating programs to address identified weaknesses}\label{sec:approach.fuzz}

We use a program generator at the top layer of the stack, i.e.\ in the same language as the shaders in the suite's tests, to generate programs that have the potential to kill mutants that the test suite does not. The generator must produce well-defined programs with deterministic output, so that the comparison between the unmutated and mutated program output can be used to identify a kill.

WGSLsmith generates well-defined WGSL compute shaders that execute deterministically on a correct WebGPU implementation (\Cref{sec:background.wgslsmith}).

\paragraph*{Executing generated programs}
Generated programs are executed by a harness that executes the test using the full stack and records its output. In our case study, a runner uses Dawn to execute the shader and record the output buffer. This causes the shader to be compiled from WGSL to SPIR-V and then by Lavapipe to LLVM IR, passing through the NIR compiler. This is the same process used by the CTS to execute tests: it is important that the program passes through the same components so that it retains its mutant detection ability once it is added to the test suite.

Each shader is executed once in an isolated process to determine which mutants it reaches. We then take the intersection of this set with the identified weaknesses, i.e.\ both unreached and surviving mutants. For each mutant in this intersection, we execute the shader with the mutant enabled. A mutant is considered to be ``killed'' under any of the following conditions: an output buffer \emph{mismatch} between the mutated and unmutated runs; a \emph{crash} during shader compilation or execution; a program \emph{timeout}, set with reference to the unmutated execution time.

\subsection{Transforming generated programs into CTS tests} \label{sec:approach.reduce}

The fuzzer-generated programs are very long and convoluted, and can be slow to execute. CTS tests should be concise, targeted, and fast to execute. Transforming mutant-killing programs into tests that can be added to the CTS is not trivial.

We first reduce the program to a small size, and then turn it into a CTS-ready test.

\paragraph*{Program reduction}

Program reduction involves incrementally decreasing the size of the program while preserving the properties that make it useful. Specifically, the reduced program must still kill the mutant, and remain well-defined.

Off-the-shelf reducers are available for many languages~\cite{creduce, perses, cvise}. However, test suites require very small and targeted tests; reducers may need to be combined or augmented with custom passes to reduce the program to an acceptable size.

We use two pre-existing reducers (Perses~\cite{perses}, C-Vise~\cite{cvise}). The reduction provided by these programs was useful but insufficient because they did not have sufficient knowledge of WGSL. We therefore also created WGSL-aware passes for inlining, dropping struct members and parameters program-wide, trimming unused input bytes, and cosmetic renaming.

We only reduce mismatch kills because these have a test oracle that is consistent with the existing CTS tests. At each stage of the reduction, we check that the unmutated Mesa runs the program as expected, and that the mutant is still detected by the output buffer. A single program may kill many mutants: we reduce with respect to individual mutants in order to produce targeted tests.
WGSLsmith re-applies its safety checks (through its \emph{reconditioning} technique~\cite{DBLP:journals/pacmpl/LecoeurMD23}) before execution of each reduced test candidate, so reduction cannot introduce undefined behaviour.

\paragraph*{Converting programs into tests}

The reduced program must then be converted into a test consistent with the suite's structure and runtime constraints. In our case study, this means adding the boilerplate needed to run the shader within the CTS, using existing tests as a template. We also map WGSLsmith's raw byte output buffers, which include alignment padding, to the typed output buffers that CTS oracles expect. Because generated tests target gaps in a downstream implementation rather than a particular feature, they rarely fit a feature-organised suite; the CTS developers preferred to keep them in a separate subtree. Finally, each added test is run on the unmutated and mutated SUT to confirm that it still kills its mutant.

\subsection{Experimental setup}\label{eval:setup}

We mutate the NIR compiler of Mesa (\Cref{sec:background.mesa}, commit \MesaHash{}), including the generic optimisations shared by Mesa's drivers. It comprises \MutatedFilesCount{} C source files (\GenFiles{} generated at build time from Python descriptions) with \NirLines{} lines of code, as counted by cloc~\cite{cloc}.\footnote{A single generated file, \NirLargestFile{}, accounts for \NirLargestFileLines{} lines (\NirLargestFileLinesPct{}) but only \NirLargestFileMutants{} mutants (\NirLargestFileMutantsPct{}): it implements algebraic optimisation rules largely as compile-time constant tables, which Dredd's mutant schemata cannot mutate.} Dredd (\Cref{sec:background.dredd}, commit \DreddHash{}) injects \MutantsTotal{} mutants into this code.

Our experiments are run against the WebGPU CTS (\Cref{sec:background.cts}, commit \CTSHash{}) using Dawn (\Cref{sec:background.webgpu}, commit \DawnHash{}), Chromium's WebGPU implementation. Dawn uses its Vulkan back-end, with Mesa's Lavapipe as the Vulkan driver; Tint, Dawn's WGSL compiler, is included in the Dawn commit.

Unless stated otherwise, we run all experiments using the shader subtree of the WebGPU CTS (\texttt{webgpu:shader,*}, \CtsShaderTests{} tests) because this is the part of the CTS that targets shader compilation.

New tests are generated by the WGSL fuzzer WGSLsmith (\Cref{sec:background.wgslsmith}, commit \WgslsmithHash{}).

All experiments run in Docker containers on AWS \texttt{m7i.2xlarge} instances (8 vCPUs, Intel Xeon Platinum 8488C, 32\,GB of memory) with gp3 EBS storage (3,000 IOPS, 125\,MB/s).

\section{Results: Identifying weaknesses in the CTS}\label{sec:eval-rq1}

In this section we address RQ1: \RQOne{}

\subsection{Computing mutant reachability}\label{sec:eval-rq1a}

We want to identify mutants that survive the test suite and therefore represent potential weaknesses.
Confirming that a mutant survives requires running every test that reaches it.
The cheapest mutants to check are therefore those reached by the fewest tests.
In this section we compare different ways of measuring reachability, as set out in~\Cref{sec:approach.weaknesses}.

We first measure reachability under the \isolated{} execution model. We then compare this with \shared{} execution models in terms of resource cost and the extent to which the results differ from \isolated{} execution. Finally, we evaluate the impact of shader caching on reachability.

\paragraph*{Isolated execution}

We run each of the \CtsShaderTests{} CTS shader tests in a separate process (one process per test),
with shader caching disabled,
and repeat this \ReachRuns{} times.
Since the \isolated{} execution model launches a fresh process for every test,
it cannot benefit from any resource sharing,
leading to each CTS run taking between \IsoHoursMin{} and \IsoHoursMax{} hours.

Each repeat reached \StabReachedPerRun{} mutants, and only \StabReachedSomeRunsOnly{} were reached in some repeats but not others. In total, \FuzzUnrSurvivors{} mutants were never reached by any test.  We discuss the possible reasons for unreached mutants in~\Cref{sec:eval-rq1b}.

\begin{table}[t]
\centering
\caption{Mutants by number of reaching tests under different execution models}
\label{tab:reach-bands}
\small
\input{results/rq1a_reach_bands.tex}
\end{table}

The first columns of \Cref{tab:reach-bands} show reachability of mutants, based on the union of reaching tests across repeats. Reachability is not evenly distributed: \MatBandVeryRarePct{} of reached mutants are reached by fewer than 0.1\% of tests (at most \MatBandVeryRareMaxTests{} tests). At the other extreme, \MatBandEveryMutants{} mutants (\MatBandEveryPct{}) are reached by every test, and no mutant is reached by more than 50\% but less than 100\% of tests. Our inspection of selected mutants reached by all tests revealed that they are often in set-up code, such as device initialisation and pipeline set-up.

The set of tests reaching each mutant is stable across repeats: \MatIsoIdentical{} of \MatIsoReached{} reached mutants (\MatIsoIdenticalPct{}) were reached by an identical set of tests in all \MatIsoRepeats{} repeats; only \MatIsoVary{} (\MatIsoVaryPct{}) vary.

\begin{finding}[label=find:cheap]
\textbf{\Isolated{} execution can reliably identify a large set of cheap-to-check mutants.} Many mutants are reached by a small number of tests; \MatBandVeryRarePct{} of reached mutants are reached by fewer than 0.1\% of CTS shader tests.
\end{finding}

\begin{finding}[label=find:iso]
\textbf{Many mutants are reachable by all tests.} \Isolated{} execution shows that a significant proportion of mutants (\MatBandEveryPct{}) can be reached by \emph{every} CTS shader test. These mutants often relate to set-up code such as device initialisation. Confirming the survival of even a single such mutant requires, in the worst case, running the entire suite against it (the check can stop early only if some test kills the mutant).
\end{finding}

\paragraph*{Shared execution}

Recall from~\Cref{sec:background.cts} that the CTS is organised as a tree, and each subtree represents a family of tests. We run the following \shared{} execution configurations:
\begin{itemize}
\item The full shader subtree.
\item One subtree per file in the full shader subtree, giving \NFileSubtrees{} file-level subtrees.
\end{itemize}

Each configuration is repeated \ShSubRepeats{} times. We launch one invocation of Dawn's CTS runner per subtree. Each invocation spawns and manages four Dawn server instances.\footnote{The default number of servers within Dawn is half of the available cores, which corresponds to four on our machines.}
Both configurations use the attribution and reset mechanism described in \Cref{sec:approach.weaknesses}, with the shader cache disabled.

\Shared{} execution is much faster than \isolated{} execution. The full subtree enables the greatest resource sharing, and consequently took only \ShSubHoursMin{}--\ShSubHoursMax{} hours to complete, which is around \ShSubSpeedup{}$\times$ faster than the \isolated{} execution model. File-level subtrees took \ShFileHoursMin{}--\ShFileHoursMax{} hours, which is still \ShFileSpeedup{}$\times$ faster than \isolated{} execution.

\Shared{} execution reaches the same total set of mutants as \isolated{} execution: only \MatShSubMissedAll{} of the \MatIsoReached{} mutants reached in isolation are never reached under \shared{} execution of the shader subtree (\MatShFileMissedAll{} under file-level subtrees). However, for these mutants, \shared{} execution records much smaller sets of reaching tests. Under both configurations, \ShSubPctFewerAll{} are reached by fewer tests than in isolation. For almost all mutants that a \shared{} run reaches (\MatShSubSubsetOfReachedPct{}), the tests reaching them under \shared{} execution are a subset of those reaching them in isolation.

Undercounting is higher in widely reached mutants. Under the shader subtree, on average only \MatShSubPctUnderVeryRareMean{} of the \MatBandVeryRareMutants{} mutants reached by fewer than 0.1\% of tests in isolation are undercounted, compared with \MatShSubPctUnderRareMean{} of those reached by 0.1--1\%, \MatShSubPctUnderModerateMean{} of those reached by 1--25\%, and every mutant reached by more than 25\%.

\paragraph*{Selecting cheap-to-check mutants based on shared counts}

This undercounting is important if counts are used to prioritise mutants.
Reachability analysis aims to identify the least-reached mutants, since checking whether the test suite kills them is cheap: only the few tests that reach a mutant need to be run.
If these counts come from \shared{} execution, the mutants selected will indeed be cheap to check, but the check may give the wrong answer.
\Shared{} execution records only a subset of the tests that reach a mutant in \isolated{} execution, so the survival analysis considers fewer tests than it should.
A mutant may therefore be reported as surviving when a test that was not considered would in fact kill it.

\begin{table}[t]
\centering
\caption{Mutants that appear to be rarely reached under \shared{} execution are often reached by many more tests in isolation}
\label{tab:selection-bands}
\small
\input{results/rq1a_selection_bands.tex}
\end{table}

For example, selecting the \MatShSubSelVeryRareMean{} mutants reached by fewer than 0.1\% of tests under \shared{} execution would include \MatShSubSelVeryRareUnderMean{} (\MatShSubSelVeryRareUnderPctMean{}) whose test list is incomplete. Of these, \MatShSubRowVeryRareEveryMean{} are reached by \emph{every} test in isolation. The results are similar for file-level subtrees: there are \MatShFileSelVeryRareMean{} mutants reached by fewer than 0.1\% of tests, of which \MatShFileSelVeryRareUnderMean{} (\MatShFileSelVeryRareUnderPctMean{}) are undercounted.

\Shared{} execution therefore cannot reliably identify the mutants that are rarely reached under \isolated{} execution.

\begin{finding}[label=find:shared]
\textbf{\Shared{} execution is fast, but it undercounts the tests that reach mutants.} Of the mutants that appear to be reached by fewer than 0.1\% of tests under \shared{} execution, \MatShSubSelVeryRareUnderPctMean{} are reached by more tests in isolation. Of these undercounted mutants, \MatShSubRowVeryRareEveryOfUnderPctMean{} are reached by every test under \isolated{} execution.
\end{finding}

\paragraph*{Shader caching}

Mesa's shader cache is stored on disk and therefore persists across processes. To illustrate its impact on reachability, we sample \CacheSubtrees{} subtrees from the execution tests, choosing one subtree per category of execution test. For each subtree we run the following configurations under both \shared{} and \isolated{} execution: shader cache off; shader cache on with an empty cache (cold); and shader cache on again in the same container as the cold cache such that the cache has been populated by one run (warm).

Under \shared{} execution, a cold cache causes a median of \CacheColdFewerPctMedian{} of mutants (up to \CacheColdFewerPctMax{}) to be reached by fewer tests, as repeated shaders are compiled only once. Using a warm cache, \CacheWarmLostPctMedian{} (up to \CacheWarmLostPctMax{}) are not reached at all, and a further \CacheWarmFewerPctMedian{} (up to \CacheWarmFewerPctMax{}) are reached by fewer tests.

Running each test in its own isolated process does not avoid the effect of the shader cache. Up to \IsoCacheColdFewerPctMax{} of mutants (median \IsoCacheColdFewerPctMedian{}) are reached by fewer tests than with no cache, because later tests reuse shaders compiled by earlier ones. With a warm cache, \IsoCacheWarmLostPctMin{}--\IsoCacheWarmLostPctMax{} (median \IsoCacheWarmLostPctMedian{}) are not reached at all.

Reachability should therefore be measured with the shader cache disabled.

\begin{finding}[label=find:cache]
  \textbf{Per-process execution alone does not guarantee isolation.}
 State that persists across processes, such as Mesa's on-disk shader cache, distorts reachability measurement: with a warm cache, a median of \IsoCacheWarmLostPctMedian{} of the mutants that a test reaches with no cache are no longer reached, even though each test runs in its own process.
\end{finding}

\paragraph*{Reachability approach used for survival analysis}\label{sec:mapping}

We use the isolated reachability analysis for the subsequent stages of test creation. We define the set of tests that reach a given mutant as the union of tests that reach that mutant across the \ReachRuns{} repeated runs. The \shared{} execution model gives a similar measure of reachability for many mutants, but it drastically undercounts the number of tests that reach mutants in initialisation code. We disable the shader cache for a similar reason: under a warm cache, tests may appear not to reach mutants that they do reach under a cold or disabled cache. \Isolated{} execution with the shader cache disabled is therefore the most conservative choice because it identifies every test that could possibly reach a particular mutant. This gives us high confidence that a mutant that survives every reaching test identified in this way truly cannot be detected by the CTS.

However, this choice involves a trade-off. \Shared{} execution is around \ShSubSpeedup{}$\times$ cheaper, and is more representative of how the CTS is typically run. Under \shared{} execution, initialisation code is exercised only by the first test in each process, so in practice the CTS has fewer opportunities to detect faults in that code than our isolated mapping suggests. However, for our purposes, confidence in survival outweighs the additional cost of computing the mapping once.

We restrict our target mutant set to those reached by at most \StabMaxTests{} tests in every repeat (\StabCandidates{} mutants) because we are interested in the least-reachable mutants. We selected the \StabMaxTests{} test threshold based on initial estimates of how many mutants our CTS survival time budget would evaluate; this is below 0.1\% of CTS tests.

For these \StabCandidates{} mutants, the set of reaching tests was stable across repeats: only \StabUnionGrew{} (\StabUnionGrewPct{}) were reached by a different set of tests in at least one repeat. For each mutant, we use the union of tests that reach it across all \StabRuns{} repeats.
For \StabDroppedUnion{} of these mutants the union exceeded \StabMaxTests{} tests, so we exclude them, leaving \StabKept{} mutants in the final mapping.

\subsection{CTS mutant survival}\label{sec:eval-rq1b}

The \FuzzUnrSurvivors{} mutants that are never reached by the CTS cannot be killed, and therefore do not need to be checked for survival. We determine which reached mutants survive starting with those that are reached by the fewest tests. These are the quickest to evaluate for survival because we need only run the small number of tests that reach them.

For each mutant, we run each test that reaches it without any mutant enabled
(caching this unmutated result for reuse with subsequent mutants reached by the same test) and then with the mutant enabled. Our experiment scripts are configured to skip mutants for which the unmutated test fails; however in practice we did not observe any such cases. The mutant is considered to be killed if a test fails, crashes, or exceeds a timeout of $\max(5\times\text{baseline}, 30\,\text{s})$. Each mutant evaluation stops at the first test that kills it, which minimises the cost of identifying killed mutants. As a result, the mutant-killing test will depend on the order in which the tests run; we use the default CTS ordering.

We repeat this analysis \SurvRuns{} times, each for 24 hours. The repeats evaluated mutants with up to \SurvMaxTestsPerRun{} reaching tests (our threshold of \StabMaxTests{} tests was never reached). Each run evaluated \SurvEvalPerRun{} mutants (the differences are due to slight variations in the progression of the analysis across repeats); \SurvEvalAll{} were evaluated by every run. Of these, \SurvKilledAll{} (\SurvKilledAllPct{}) were killed in every run and \SurvSurvivors{} survived in every run; only \SurvInconsistent{} had inconsistent outcomes. We class mutants as survivors when they survive in every run: these are the mutants that we are most confident cannot be killed by the CTS.

Determining that a mutant is killed is much quicker than confirming that it survives. Killed mutants took a mean of \SurvKilledMeanSeconds{}\,s to evaluate (median \SurvKilledMedianSeconds{}\,s) compared to \SurvSurvivedMeanSeconds{}\,s (median \SurvSurvivedMedianSeconds{}\,s) for survivors, because every reaching test must be run for survivors. Interestingly, killed mutants are highly likely to be killed by the first reaching test that is evaluated: of the killed mutants reached by more than one test, \SurvKilledFirstTestPct{} are killed by the first test run.

\begin{finding}[label=find:survival]
  \textbf{Confirming survivors is much costlier than finding kills.} Among killed mutants reached by more than one test, \SurvKilledFirstTestPct{} are killed by the first test run against them, so a kill is usually established after a single test execution.
  Confirming a survivor, by contrast, requires running every reaching test.
  The cost of survival analysis is therefore governed by the number of survivors and how widely they are reached,
  which is why prioritising least-reached mutants is effective.
\end{finding}

\paragraph*{Location of unreached mutants}

Unreached mutants are clustered in NIR source files that are generated at build time.
These files contain \UnreachedGenPct{} of all unreached mutants. Within hand-written source files, unreached mutants mostly lie in whole compiler passes that the CTS never executes: \UnreachedWholeFiles{} of the \UnreachedHandWrittenFiles{} hand-written files are entirely unreached, accounting for \UnreachedWholeFilesMutants{} of unreached mutants. These include passes used only by other drivers, and debug code such as \texttt{nir\_print.c}, which prints NIR and so is never exercised by a conformance test. \Cref{tab:unreached-files} shows the files, and the functions within them, that contain the most unreached mutants.

Many unreached mutants lie in code that WebGPU shaders cannot exercise.
Shaders are written in WGSL and compiled to SPIR-V by Tint before reaching Mesa,
so NIR code that handles features WGSL cannot express will be unreachable.
We illustrate this with the unreached mutants in constant folding: \CfUnreachedNotWebGPUPct{} are in operations on sizes that WGSL cannot express, such as vectors wider than four components, and so are unreachable from WebGPU with any driver. A further \CfUnreachedHwPct{} are in hardware-specific opcodes, which Lavapipe does not use but which may be reachable with other drivers. The remaining \CfUnreachedGenericPct{} are in generic constant-folding operations, and are likely unreached because Tint folds constant expressions before the shader reaches Mesa.

\begin{table}[t]
\centering\small
\caption{Files with the most unreached mutants, each followed by its two functions with the most such mutants.}
\label{tab:unreached-files}
\input{results/rq1b_unreached_files.tex}
\end{table}

\begin{finding}[label=find:unreached]
\textbf{Many unreached mutants are out of scope for WebGPU.} Unreached mutants are concentrated in code related to types that WGSL does not support, rather than evenly spread across the compiler.
\end{finding}

\paragraph*{Location of surviving mutants}

Survivors are concentrated in a small number of functions that the CTS reaches but does not detect changes within. For example, within constant folding, the survivors cluster in the evaluation of vector construction and comparison: \texttt{evaluate\_vec4} has 425 surviving mutants and only 43 killed.

Not all survivors represent true weaknesses in the CTS. Besides equivalent mutants, some survivors in debug code are a lower priority for testing, and some in optimisation code may only cause a missed optimisation: they change the generated code but not the shader's behaviour, so no behavioural oracle such as the CTS can detect them.

\section{Results: Generating tests for identified weaknesses}\label{sec:rq2}

In \Cref{sec:eval-rq1} we identify two areas of potential weakness in the CTS: (i) the \FuzzSurvivors{} consistent survivors that the CTS shader tests reach but do not kill; and (ii) the \FuzzUnrSurvivors{} mutants never reached by CTS shader tests---while many of these, as we have discussed, are fundamentally unreachable, it is likely that a good percentage of them could be reached, and killed, by suitable tests. We now assess RQ2: \RQTwo{}

We run test generation trials separately on the survivors and unreached mutants because they exhibit different characteristics and may pose different challenges for test generation, and because the far larger unreached set would otherwise dominate the fuzzing time.

We run \FuzzTrials{} independent trials of \FuzzHours{} hours each using the WGSL fuzzer WGSLsmith to attempt to kill each of these categories of mutants. Recall from \Cref{sec:approach.fuzz} that WGSLsmith generates random, deterministic WGSL programs, and that a program kills a mutant if enabling the mutant causes an observable change in its behaviour (output buffer mismatch, crash or timeout). Each trial is seeded with its own random master seed.

Each program is run once per target mutant it reaches, so throughput is dominated by mutant runs rather than generation: a median of \FuzzMedianTargetsPerProgram{} mutant runs per program for survivors and \FuzzUnrMedianTargetsPerProgram{} for unreached mutants, giving an average of \FuzzProgramsMean{} and \FuzzUnrProgramsMean{} programs per trial respectively.

\begin{figure}[t]
\centering
\includegraphics[width=\columnwidth]{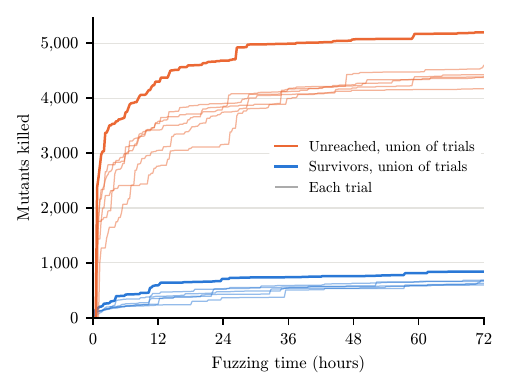}
\caption{Mutants killed over fuzzing time.}
\label{fig:fuzz-over-time}
\end{figure}

Across all trials, the generated programs reached \FuzzReachedUnion{} survivors and killed \FuzzUnion{} of them, mostly through output mismatches (\FuzzUnionMismatch{}), followed by crashes (\FuzzUnionCrash{}) and timeouts (\FuzzUnionTimeout{}). They also reached \FuzzUnrReachedUnion{} of the \FuzzUnrSurvivors{} unreached mutants (\FuzzUnrReachedUnionPct{}), exercising code that the CTS never executes, and killed \FuzzUnrUnion{} (\FuzzUnrKilledOfReachedPct{}) of these; here crashes made up a much larger share of kills (\FuzzUnrUnionCrash{} crashes, \FuzzUnrUnionMismatch{} output mismatches and \FuzzUnrUnionTimeout{} timeouts).

The difference in kill types is likely to be because a mutant that crashes the compiler whenever its code executes would be killed by any CTS test that reaches it. Survivors can therefore only crash on some inputs, whereas unreached mutants still include those that crash unconditionally. The progression of kills also differs: survivor kills grow steadily throughout, whereas unreached kills slow markedly after the first few hours (\Cref{fig:fuzz-over-time}).

\begin{finding}[label=find:fuzz-surv]
\textbf{Fuzzing kills mutants that the CTS reaches but does not detect.} WGSLsmith-generated programs killed \FuzzUnion{} of the \FuzzSurvivors{} CTS survivors, mostly through output mismatches, which provide an expected output for a new test. Kills were still accumulating at the end of our fuzzing budget.
\end{finding}

\begin{finding}[label=find:fuzz-unr]
\textbf{Fuzzing extends reach beyond the CTS, but quickly saturates.}
Generated programs reached \FuzzUnrReachedUnionPct{} of the mutants that no CTS shader test reaches, but new kills levelled off within the first few hours; this is consistent with much of this code being out of scope for WebGPU.
\end{finding}

\section{Integrating generated tests into the CTS}\label{sec:eval-rq3}

RQ2 shows that fuzzing kills \FuzzUnion{} survivors. However, the fuzz-generated programs cannot be directly included in the CTS: they are large, convoluted, and not in the correct format. In this section we turn to RQ3: \RQThree{} We discuss the steps and tooling required to convert a mutant-killing program to a CTS test, and our experience working with the CTS developers to land a first batch of tests.

\subsection{Program selection}

We select a subset of \RedN{} of the \FuzzUnion{} survivor kills to illustrate the reduction process, choosing output mismatch kills only because these have an oracle that is consistent with the expected structure of the CTS. Our selection covers two groups:
\begin{itemize}
    \item Clustered: \RedNeighbourMutants{} mutants from \RedNeighbourGroups{} source lines, each line with two to four killed mutants (i.e.\ different mutations of the same line). We select these to explore whether clustered mutants require different tests; we expect that sets of mutants that are equivalent to one another (but not to the original SUT) should reduce to the same minimised test.
    \item Dispersed: \RedDispersed{} kills, one per function, from \RedDispersedFiles{} files. We select these to explore the extent to which reduction varies with respect to different mutants.
\end{itemize}

We reduce each program with Perses, C-Vise and our WGSL passes as set out in~\Cref{sec:approach.reduce}.

The sample programs are reduced by a median of \RedPctMedian{} (\RedPctMin{}--\RedPctMax{}), from \RedLinesBeforeMedian{} to \RedLinesReducedMedian{} lines, in a median of \RedMinutesMedian{} minutes (\RedMinutesMin{}--\RedMinutesMax{}). \Cref{tab:reduction} shows the contribution of each reduction stage.

\begin{table}[t]
\centering
\caption{Size in bytes of the \RedN{} selected fuzzer programs after each reduction stage.}
\label{tab:reduction}
\small
\input{results/rq3_reduction_table.tex}

\end{table}

Once we reduce the program, we apply a short final pass that simplifies the safety checks that WGSLsmith puts in place as part of its reconditioning technique~\cite{DBLP:journals/pacmpl/LecoeurMD23}, and makes the shader more readable; this includes inlining WGSLsmith's helpers where possible, and renaming generated identifiers. Polished programs have a median of \RedPolishedBytesMedian{} bytes and \RedLinesPolishedMedian{} lines (last row of \Cref{tab:reduction}). Every change at this stage is automatically re-checked to ensure that the test still kills the mutant.

\paragraph*{Reduced program characteristics}

The \RedN{} reduced programs between them kill \RedCovered{} survivors; each kills a median of \RedAlsoKillsMedian{} besides its target. The \RedNeighbourSharedProgram{} clustered mutants killed by the same fuzzer program reduce to \RedNeighbourDistinct{} tests, one per source location. This means that a single test covers several mutations of the same expression. Such mutants may be equivalent to each other.

Some reduced programs do not require any input buffer at all: for \RedInputNone{} of the \RedN{} polished programs, the mutant is triggered by the program's structure and constants alone; mutated code runs when the shader is compiled (e.g.\ constant folding), so no runtime input is needed to reach it. This is in contrast to CTS tests, which mostly pass values in through buffers.

\begin{finding}[label=find:reduce]
\textbf{Fuzzer programs can be reduced to concise, targeted tests, but generic reducers are not enough.} Perses and C-Vise shrink WGSL programs effectively, but final WGSL-specific passes deliver even stronger reduction.
\end{finding}

\subsection{Integration into the CTS}

Once reduced and polished, each program must be turned into a CTS test. The CTS is written in TypeScript, and every test of this kind needs the same surrounding code: creating the input buffers, building the compute pipeline, dispatching the shader, and comparing the output buffer with the expected values using the CTS's own helpers. We therefore write this code once in a single template test. We then add each shader, with its input and expected output, as a separate case of that test.

We discussed the tests with the CTS developers~\cite{cts_mutation_issue, cts_mutation_pr}. They found the tests ``readable and to the point'' and noted that such tests ``increase the ability of the suite to find potential defects in implementations''; a reviewer of our pull request described them as ``quite simple with minimal runner code''. They requested that each test record which mutant it came from (the Mesa commit, file and line), and that the tests be kept in a separate subtree of the suite. An initial batch of five tests, following these conventions, have been merged into the CTS~\cite{cts_mutation_pr}.

\begin{finding}[label=find:integrate]
\textbf{Integrating generated tests is shaped by developer preferences.} The CTS developers asked for each test to record the mutant it came from and to sit in its own subtree, separate from the suite's feature-organised tests.
\end{finding}

\section{Related work}\label{sec:related_work}

Mutation analysis and testing have a rich history as techniques for evaluating and enhancing the quality of test suites and testing tools~\cite{Ammann_Offutt_2008,mutation_survey,budd,1646911}.

Significant attention has been given to applying mutation testing at scale. Google applied mutation testing to help developers write better tests for code changes~\cite{google_at_scale}. Similar to our reachability-based prioritisation, $\mu$SE~\cite{muse} discards mutants that fail to compile or do not lie on an executable program path, reducing the number of ineffective mutants that must be analysed~\cite{muse}. Search-based mutant selection is used in~\cite{search_based_mutant_selection} to reduce the number of mutants for analysis.
Some attempts have been made to integrate mutation testing with production CI/CD pipelines; these report technical issues arising from attempting to integrate mutation testing with existing test suites and build systems such as dependency clashes~\cite{ci_cd_integration}. The concept of commit-specific mutants is discussed in~\cite{commit_mutants_2}.
An alternative mutant prioritisation approach to reachability is to use a statistical estimator to predict which mutants are most likely to be killable or killed~\cite{predicting_kills, statistical_killing}. We expect that given the multi-component nature of our SUT, prediction-based approaches are unlikely to be suitable for our context.

Our work has used the Dredd tool~\cite{SPLASH-ISSTA-Dredd}.
A practical alternative tool is Mull~\cite{mull}, which mutates LLVM bitcode. However, this would require invasive
changes to Mesa's build system because it requires all code to be first compiled to LLVM bitcode. SRCIROR~\cite{srciror} and
MUSIC~\cite{music} mutate C/C++ source or IR, but without mutant
schemata, so each mutant would require recompiling the mutated part of
Mesa and re-linking the whole project. Machine learning
has been used to guide mutant generation~\cite{deep_mutation}.

Regarding test generation,
$\mu$Test~\cite{fraser_zeller} uses a genetic algorithm to generate
unit tests that kill mutants of Java classes. The oracles are
assertions on the current behaviour of the class under test. This approach
underpins EvoSuite~\cite{evosuite}, which generates unit tests for Java
classes using search-based techniques; scaling challenges are addressed
in~\cite{evosuite_at_scale} through program state analysis and
whole-test-suite generation. MOTIF~\cite{lee2024motiftoolmutationtesting}
also generates unit tests, for components of cyber-physical systems,
though the systems studied are relatively small.
Our work is notable in our focus on using E2E tests to kill mutants, in particular using WGSLsmith~\cite{wgslsmith}.

Potential alternatives to WGSLsmith include the DarthShader shader generation tool~\cite{darthshader},
and WebGlitch~\cite{webglitch} which targets the full WebGPU pipeline.
However, DarthShader does not generate well-formed, deterministic shaders,
and WebGlitch relies on WGSLsmith for shader generation.
Prior work used the GLFuzz (also known as GraphicsFuzz)~\cite{10.1145/3133917} framework to enhance the Vulkan Conformance Test Suite based on code coverage gaps~\cite{DBLP:conf/ecoop/DonaldsonET19}, but did not consider mutation coverage.

\section{Conclusion and further work}

We have shown that combining mutation testing with fuzzing can strengthen a production E2E test suite, using the WebGPU CTS and Mesa's NIR compiler as a case study. Using per-test reachability to prioritise potential weaknesses, we generated programs that kill \FuzzUnrUnion{} of the \FuzzUnrSurvivors{} mutants unreached by the CTS and \FuzzUnion{} of the \FuzzSurvivors{} that are reached by but survive the CTS, and reduced them automatically into CTS-ready tests, five of which have been accepted into the CTS.

Areas for further work include alternative strategies for prioritising mutants. Our strategy minimises the cost of survival analysis, but the least-reached mutants are not necessarily the most important; prioritising mutants in critical code, or those likely to correspond to real faults, may justify a larger evaluation budget. In addition, many generated programs kill overlapping sets of mutants, so test selection techniques are needed to maintain a small, non-redundant set of tests rather than one test per kill. Finally, each stage of our approach is independent of the others, so improvements to any one component would increase the efficacy of the whole workflow: a fuzzer that reaches more of the compiler, or a reducer with deeper knowledge of WGSL, would directly yield more and smaller tests.

\bibliographystyle{IEEEtran}
\bibliography{IEEEabrv,refs}

\end{document}

%% file: macros.tex
\newcommand{\shared}{\emph{shared}}
\newcommand{\Shared}{\emph{Shared}}
\newcommand{\isolated}{\emph{isolated}}
\newcommand{\Isolated}{\emph{Isolated}}

\newcommand{\RQOne}{How can weaknesses in an existing test suite be identified and prioritised, and what are the associated costs?}

\newcommand{\RQTwo}{To what extent can fuzzing generate tests that address gaps in the existing test suite?}

\newcommand{\RQThree}{What are the costs and scalability challenges of transforming fuzz-generated programs into production-ready tests?}

\newcommand{\NFileSubtrees}{458}

\newcommand{\MutantMatrixTimeYEARS}{191}
\newcommand{\MutantMatrixTimeCPUYEARS}{764}

\newcommand{\DreddHash}{\texttt{7b08777}}
\newcommand{\MesaHash}{\texttt{ba8eaab}}
\newcommand{\DawnHash}{\texttt{9de0fd6}}
\newcommand{\WgslsmithHash}{\texttt{cb4d9a8}}
\newcommand{\CTSHash}{\texttt{5975f53}}

%% file: includes.tex
\usepackage{graphicx}
\usepackage{booktabs}
\usepackage{siunitx}
\usepackage{amsmath,amssymb,amsfonts}
\usepackage{textcomp}
\usepackage{xcolor}
\usepackage{footmisc}
\usepackage{url}
\usepackage{array}
\usepackage{tcolorbox}
\usepackage{hyperref}
\usepackage[capitalise]{cleveref}
\usepackage{cite}

\newtcolorbox[auto counter]{finding}[1][]{%
  colback=gray!8, colframe=gray!55!black,
  boxrule=0.5pt, arc=1.5pt,
  left=4pt, right=4pt, top=3pt, bottom=3pt,
  before skip=6pt plus 2pt, after skip=6pt plus 2pt,
  fontupper=\small,
  title={Finding~\thetcbcounter}, fonttitle=\bfseries, coltitle=black,
  detach title, before upper={\tcbtitle:\ },
  #1}
\crefname{tcb@cnt@finding}{Finding}{Findings}
\Crefname{tcb@cnt@finding}{Finding}{Findings}

%% file: results/setup_generated_macros.tex
\newcommand{\MutatedFilesCount}{231}
\newcommand{\MutantsTotal}{837{,}386}
\newcommand{\GenFiles}{three}

\newcommand{\NirLines}{3{,}768{,}230}

\newcommand{\NirLargestFile}{\texttt{nir\_opt\_algebraic.c}}
\newcommand{\NirLargestFileLines}{3{,}632{,}586}
\newcommand{\NirLargestFileLinesPct}{96\%}
\newcommand{\NirLargestFileMutants}{43{,}414}
\newcommand{\NirLargestFileMutantsPct}{5.2\%}

%% file: results/rq1a_reachability_macros.tex
\newcommand{\ReachRuns}{5}

%% file: results/rq1a_stability_macros.tex
\newcommand{\StabRuns}{5}
\newcommand{\StabMaxTests}{100}
\newcommand{\StabReachedPerRun}{113{,}963--113{,}965}

\newcommand{\StabReachedSomeRunsOnly}{3}

\newcommand{\StabCandidates}{22{,}262}
\newcommand{\StabUnionGrew}{106}
\newcommand{\StabUnionGrewPct}{0.5\%}

\newcommand{\StabDroppedUnion}{104}

\newcommand{\StabKept}{22{,}158}

%% file: results/rq1b_survival_macros.tex
\newcommand{\SurvRuns}{5}
\newcommand{\SurvEvalPerRun}{15{,}088--15{,}606}

\newcommand{\SurvEvalAll}{15{,}088}

\newcommand{\SurvSurvivors}{9{,}008}

\newcommand{\SurvKilledAll}{6{,}077}
\newcommand{\SurvKilledAllPct}{40.3\%}
\newcommand{\SurvInconsistent}{3}

\newcommand{\SurvMaxTestsPerRun}{28--36}

%% file: results/rq1b_killrate_macros.tex
\newcommand{\SurvKilledMeanSeconds}{2}
\newcommand{\SurvKilledMedianSeconds}{1}

\newcommand{\SurvSurvivedMeanSeconds}{8}
\newcommand{\SurvSurvivedMedianSeconds}{5}

\newcommand{\SurvKilledFirstTestPct}{94.5\%}

%% file: results/rq2_fuzz_macros.tex
\newcommand{\FuzzTrials}{5}
\newcommand{\FuzzSurvivors}{9{,}008}
\newcommand{\FuzzHours}{72}

\newcommand{\FuzzProgramsMean}{487}

\newcommand{\FuzzUnion}{841}

\newcommand{\FuzzUnionMismatch}{663}
\newcommand{\FuzzUnionCrash}{164}
\newcommand{\FuzzUnionTimeout}{14}

\newcommand{\FuzzMedianTargetsPerProgram}{874}

\newcommand{\FuzzReachedUnion}{3{,}903}

%% file: results/rq1a_shared_macros.tex
\newcommand{\ShSubRepeats}{5}
\newcommand{\ShSubPctFewerAll}{72.8\%}

%% file: results/rq1a_runtime_macros.tex
\newcommand{\IsoHoursMin}{67}
\newcommand{\IsoHoursMax}{78}

\newcommand{\ShSubHoursMin}{1.8}
\newcommand{\ShSubHoursMax}{2.2}

\newcommand{\ShSubSpeedup}{37}

\newcommand{\ShFileHoursMin}{5.8}
\newcommand{\ShFileHoursMax}{7.3}

\newcommand{\ShFileSpeedup}{12}

%% file: results/rq1b_survivors_macros.tex
\newcommand{\UnreachedGenPct}{64.6\%}
\newcommand{\UnreachedWholeFiles}{149}
\newcommand{\UnreachedWholeFilesMutants}{161{,}775}

\newcommand{\UnreachedHandWrittenFiles}{228}

%% file: results/rq2_unreached_fuzz_macros.tex
\newcommand{\FuzzUnrSurvivors}{723{,}420}

\newcommand{\FuzzUnrProgramsMean}{190}

\newcommand{\FuzzUnrUnion}{5{,}199}

\newcommand{\FuzzUnrUnionMismatch}{2{,}749}
\newcommand{\FuzzUnrUnionCrash}{2{,}261}
\newcommand{\FuzzUnrUnionTimeout}{189}

\newcommand{\FuzzUnrMedianTargetsPerProgram}{2{,}248}

\newcommand{\FuzzUnrReachedUnion}{11{,}123}
\newcommand{\FuzzUnrReachedUnionPct}{1.5\%}

\newcommand{\FuzzUnrKilledOfReachedPct}{46.7\%}

%% file: results/rq1a_matrix_macros.tex
\newcommand{\MatIsoRepeats}{5}
\newcommand{\MatIsoReached}{113{,}966}

\newcommand{\MatIsoIdentical}{113{,}818}
\newcommand{\MatIsoIdenticalPct}{99.9\%}
\newcommand{\MatIsoVary}{148}
\newcommand{\MatIsoVaryPct}{0.1\%}

\newcommand{\MatShSubSubsetOfReachedPct}{99.4--99.5\%}
\newcommand{\MatShSubMissedAll}{2}

\newcommand{\MatShFileMissedAll}{4}

\newcommand{\MatShSubPctUnderVeryRareMean}{5\%}

\newcommand{\MatBandVeryRareMutants}{25{,}771}
\newcommand{\MatBandVeryRarePct}{22.6\%}

\newcommand{\MatBandVeryRareMaxTests}{223}

\newcommand{\MatShSubPctUnderRareMean}{65\%}

\newcommand{\MatShSubPctUnderModerateMean}{90\%}

\newcommand{\MatBandEveryMutants}{28{,}163}
\newcommand{\MatBandEveryPct}{24.7\%}

\newcommand{\MatShSubSelVeryRareMean}{31{,}347}

\newcommand{\MatShSubSelVeryRareUnderMean}{6{,}957}

\newcommand{\MatShSubSelVeryRareUnderPctMean}{22\%}

\newcommand{\MatShFileSelVeryRareMean}{30{,}123}

\newcommand{\MatShFileSelVeryRareUnderMean}{5{,}881}

\newcommand{\MatShFileSelVeryRareUnderPctMean}{20\%}

\newcommand{\MatShSubRowVeryRareEveryMean}{1{,}945}

\newcommand{\MatShSubRowVeryRareEveryOfUnderPctMean}{28\%}

%% file: results/rq1a_cache_macros.tex
\newcommand{\CacheSubtrees}{13}

\newcommand{\CacheColdFewerPctMedian}{2.3\%}

\newcommand{\CacheColdFewerPctMax}{7.7\%}

\newcommand{\CacheWarmLostPctMedian}{6.0\%}

\newcommand{\CacheWarmLostPctMax}{7.8\%}
\newcommand{\CacheWarmFewerPctMedian}{0.3\%}

\newcommand{\CacheWarmFewerPctMax}{7.9\%}

%% file: results/rq1a_isocache_macros.tex
\newcommand{\IsoCacheColdFewerPctMedian}{2.3\%}

\newcommand{\IsoCacheColdFewerPctMax}{8.1\%}

\newcommand{\IsoCacheWarmLostPctMedian}{6.0\%}
\newcommand{\IsoCacheWarmLostPctMin}{2.8\%}
\newcommand{\IsoCacheWarmLostPctMax}{7.8\%}

%% file: results/rq3_reduction_macros.tex
\newcommand{\RedN}{38}

\newcommand{\RedPctMedian}{93\%}
\newcommand{\RedPctMin}{85\%}
\newcommand{\RedPctMax}{98\%}
\newcommand{\RedLinesBeforeMedian}{88}
\newcommand{\RedLinesReducedMedian}{35}
\newcommand{\RedLinesPolishedMedian}{35}
\newcommand{\RedPolishedBytesMedian}{931}

\newcommand{\RedMinutesMedian}{4}
\newcommand{\RedMinutesMin}{2}
\newcommand{\RedMinutesMax}{26}
\newcommand{\RedCovered}{540}
\newcommand{\RedAlsoKillsMedian}{40}

\newcommand{\RedNeighbourMutants}{18}
\newcommand{\RedNeighbourGroups}{5}
\newcommand{\RedNeighbourSharedProgram}{16}
\newcommand{\RedNeighbourDistinct}{5}

\newcommand{\RedDispersed}{20}

\newcommand{\RedDispersedFiles}{7}
\newcommand{\RedInputNone}{18}

%% file: results/rq1b_const_folding_macros.tex
\newcommand{\CfUnreachedHwPct}{4.0\%}

\newcommand{\CfUnreachedNotWebGPUPct}{55.1\%}

\newcommand{\CfUnreachedGenericPct}{37.2\%}

%% file: results/setup_cts_counts.tex
\newcommand{\CtsTestsTotal}{285{,}552}
\newcommand{\CtsShaderTests}{226{,}768}

%% file: results/rq1a_reach_bands.tex
\setlength{\tabcolsep}{4pt}
\begin{tabular}{lrrr}
\toprule
Reaching tests & \multicolumn{3}{c}{Mutants} \\
\cmidrule(lr){2-4}
(\% of tests) & Isolated & Subtree & File subtrees \\
\midrule
$<$0.1\% & 25{,}771 & 31{,}341 & 30{,}125 \\
0.1--1\% & 11{,}689 & 12{,}077 & 15{,}304 \\
1--25\% & 25{,}654 & 70{,}546 & 68{,}533 \\
25--50\% & 22{,}689 & -- & -- \\
50\%--$<$100\% & -- & -- & -- \\
100\% (every test) & 28{,}163 & -- & -- \\
\midrule
Not reached & 723{,}420 & 723{,}422 & 723{,}424 \\
\bottomrule
\end{tabular}

%% file: results/rq1a_selection_bands.tex
\setlength{\tabcolsep}{4pt}
\begin{tabular}{lrrrr}
\toprule
Shared reach & & \multicolumn{3}{c}{Undercounted} \\
\cmidrule(lr){3-5}
(\% of tests) & Selected & Count & \% & \begin{tabular}[b]{@{}c@{}}Reached by every\\test in isolation\end{tabular} \\
\midrule
$<$0.1\% & 31{,}347 & 6{,}957 & 22 & 1{,}945 \\
0.1--1\% & 12{,}346 & 8{,}218 & 67 & 279 \\
1--25\% & 70{,}269 & 67{,}783 & 96 & 25{,}939 \\
\bottomrule
\end{tabular}

%% file: results/rq1b_unreached_files.tex
\footnotesize
\setlength{\tabcolsep}{3pt}
\begin{tabular}{lrrr}
\toprule
\textbf{File} / function & Mutants & Unreached & \% \\
\midrule
\textbf{\texttt{nir\_constant\_expressions.c}} & 452{,}423 & 435{,}074 & 96 \\
\texttt{nir\_eval\_const\_opcode()} & 16{,}925 & 15{,}015 & 89 \\
\texttt{evaluate\_vec16()} & 6{,}516 & 6{,}516 & 100 \\
\addlinespace
\textbf{\texttt{nir\_opt\_algebraic.c}} (gen) & 43{,}414 & 32{,}272 & 74 \\
\texttt{nir\_opt\_algebraic\_befo}\ldots\texttt{()} & 6{,}202 & 6{,}202 & 100 \\
\texttt{nir\_opt\_algebraic\_befo}\ldots\texttt{()} & 6{,}202 & 6{,}202 & 100 \\
\addlinespace
\textbf{\texttt{nir\_opt\_varyings.c}} & 16{,}171 & 16{,}171 & 100 \\
\texttt{try\_move\_postdominator()} & 1{,}303 & 1{,}303 & 100 \\
\texttt{backward\_inter\_shader}\ldots\texttt{()} & 1{,}119 & 1{,}119 & 100 \\
\addlinespace
\textbf{\texttt{nir\_opt\_load\_store\_vectorize.c}} & 11{,}240 & 11{,}240 & 100 \\
\texttt{vectorize\_loads()} & 745 & 745 & 100 \\
\texttt{vectorize\_stores()} & 712 & 712 & 100 \\
\addlinespace
\textbf{\texttt{nir\_print.c}} & 9{,}726 & 9{,}726 & 100 \\
\texttt{print\_intrinsic\_instr()} & 1{,}797 & 1{,}797 & 100 \\
\texttt{print\_shader\_info()} & 1{,}000 & 1{,}000 & 100 \\
\bottomrule
\end{tabular}

%% file: results/rq3_reduction_table.tex
\begin{tabular}{lrrrr}
\toprule
& \multicolumn{4}{c}{Bytes} \\
\cmidrule(lr){2-5}
Stage & Median & Mean & Min & Max \\
\midrule
Fuzzer program & 10{,}431 & 11{,}311 & 4{,}515 & 19{,}014 \\
After Perses & 3{,}306 & 3{,}631 & 899 & 7{,}065 \\
After C-Vise & 1{,}032 & 1{,}043 & 332 & 2{,}127 \\
After WGSL pass & 569 & 682 & 312 & 1{,}172 \\
\midrule
+ safety checks & 1{,}095 & 1{,}201 & 319 & 2{,}858 \\
Polished  & 931 & 1{,}032 & 319 & 2{,}366 \\
\bottomrule
\end{tabular}